\documentclass[aps,twocolumn,prl,superscriptaddress]{revtex4-2}
\usepackage{amsmath}
\usepackage{amssymb}
\usepackage{amsfonts}
\usepackage{color}
\usepackage{graphicx}
\usepackage{bm}

\newcommand{\Wi}{\mathrm{Wi}}
\renewcommand{\Re}{\mathrm{Re}}
\renewcommand{\c}{\mathbf{c}}
\newcommand{\mysection}[1]{\textsl{#1 }}

\begin{document}

\title{Coherent structures of purely elastic turbulence in pipe flow}

\author{\mbox{Keaton J. Burns}}
\email{kjburns@mit.edu}
\affiliation{Department of Mathematics, Massachusetts Institute of Technology, Cambridge, MA 02139, USA}
\affiliation{Center for Computational Astrophysics, Flatiron Institute, New York, NY 10010, USA}

\author{\mbox{Jeffrey S. Oishi}}
\affiliation{Program in Integrated Applied Mathematics \& Department of Mechanical Engineering, University of New Hampshire, Durham, NH 03824, USA}

\author{\mbox{Calum S. Skene}}
\affiliation{School of Physics and Astronomy, University of Edinburgh, Edinburgh, EH9 3FD, UK}

\author{\mbox{Daniel Lecoanet}}
\affiliation{Center for Computational Astrophysics, Flatiron Institute, New York, NY 10010, USA}
\affiliation{Department of Engineering Sciences and Applied Mathematics, Northwestern University, Evanston, IL 60208, USA}

\author{\mbox{Benjamin P. Brown}}
\affiliation{Laboratory for Atmospheric and Space Physics \& Department of Astrophysical and Planetary Sciences, University of Colorado Boulder,
Boulder, CO 80309, USA}

\author{\mbox{Moritz Linkmann}}
\affiliation{School of Mathematics \& Maxwell Institute for Mathematical Sciences, University of Edinburgh, Edinburgh, EH9 3FD, UK}

\author{\mbox{Geoffrey M. Vasil}}
\affiliation{School of Mathematics \& Maxwell Institute for Mathematical Sciences, University of Edinburgh, Edinburgh, EH9 3FD, UK}

\author{\mbox{Alexander Morozov}}
\affiliation{School of Physics and Astronomy, University of Edinburgh, Edinburgh, EH9 3FD, UK}

\begin{abstract}
We report coherent structures in viscoelastic pipe flow at vanishingly small Reynolds number.
Using linear stability analysis and large-scale direct numerical simulations of a model polymer solution, we show that the flow organizes into axisymmetric nonlinear traveling waves known as ``narwhals''.
These states emerge regardless of whether the laminar flow is linearly stable or subject to a weak, purely elastic center-mode instability promoted by shear thinning.
In sufficiently long pipes, narwhals become localized and, in contrast to their planar counterparts, remain stable against fully three-dimensional perturbations.
Our results indicate that these robust traveling waves should be directly observable in pipe-flow experiments using dilute polymer solutions.
We hypothesize that purely elastic turbulence in a pipe is organized around such persistent coherent structures, with chaotic dynamics arising from their relative collective motion rather than from an instability of the individual structures.
\end{abstract}

\maketitle

The transition to turbulence in parallel shear flows, such as pressure-driven channel and pipe flows, remains one of the central unresolved problems in classical physics.
In Newtonian fluids, recent experimental and theoretical work has identified spatially localized coherent states, `spots' or `puffs' \cite{Graham2021,Tuckerman2020}, as the building blocks of the transition, with their splitting and decay defining the onset of space-filling turbulence as a non-equilibrium phase transition in the directed percolation universality class \cite{Avila2011,Barkley2016,Avila2023}.
Yet, this complexity pales in comparison to the challenges posed by transitions to chaotic flows in complex fluids, such as liquid crystals \cite{Kang2006,Wychowaniec2021} or worm-like micelles \cite{Fardin2010}, where little is known about their origins.
In this Letter, we focus on an archetypal case -- elastic turbulence exhibited by polymer solutions at vanishing inertia.

Many everyday fluids, such as polymer solutions and colloidal suspensions, exhibit non-Newtonian flow phenomena \cite{Bird1987} (e.g., the Weissenberg effect and shear thinning/thickening), and elastic turbulence is one of the most striking examples thereof: steady forcing of a dilute polymer solution generates a chaotic, multi-scale flow \cite{Groisman2000,Steinberg2021,Datta2022}.
Unlike its inertial Newtonian counterpart, elastic turbulence is powered by elastic stresses arising from flow-induced polymer stretching, and can develop even at vanishingly small Reynolds numbers \cite{Larson2000}.
The strength of the elastic forces is quantified by the dimensionless Weissenberg number, $\Wi$, the product of a characteristic shear rate and the polymer relaxation time, which plays a role analogous to that of the Reynolds number in these flows.

Elastic turbulence readily occurs in flows with curved streamlines (e.g., swirling flows), where strong elastic ``hoop'' stresses induce a linear instability at a critical $\Wi$ \cite{Shaqfeh1996,McKinley1996}, with chaotic flow ensuing at higher $\Wi$ \cite{Groisman2000,Groisman2004,Schiamberg2006}.
By contrast, flows of Boger fluids through straight channels and pipes lack a linear instability in the experimentally accessible regime \cite{Ho1977,Wilson1999,Sanchez2022}.
Nevertheless, experiments have demonstrated that dilute polymer solutions become turbulent even in these linearly stable geometries \cite{Bertola2003,Bonn2011,Pan2013,Qin2017,Qin2019,Steinberg2022}, implying a subcritical transition triggered by finite-amplitude disturbances \cite{Morozov2007,Morozov2019}.

Recent theoretical work has begun to uncover this subcritical route.
At extreme parameters ($\Wi \sim 10^{3}$ and very low polymer concentrations), a linear instability was discovered in parallel shear flows \cite{Khalid2021,Buza2022,Kerswell2024}, giving rise to nonlinear traveling-wave solutions in two-dimensional (2D) viscoelastic channel flow, known as ``arrowheads'', that persist far beyond the narrow linearly unstable regime \cite{Page2020,Buza2022a}.
Structurally similar states, ``narwhals'', were found in purely elastic channel flow under experimentally relevant conditions \cite{Morozov2022}, although whether they connect to the linear instability is currently unknown.
While such 2D coherent structures reproduce some features of the experimentally observed flows, they are regular traveling-wave states rather than chaotic ones.
Crucially, in channel flow they are linearly unstable to three-dimensional (3D) perturbations: embedded in a 3D channel, they rapidly develop spanwise undulations and break down into disordered flow \cite{Lellep2023,Lewy2026} closely resembling experimental realizations of elastic turbulence \cite{Lellep2024}.

While this purely elastic scenario is now well established in straight channels, its general applicability to other parallel shear flows is currently unknown; in pipes, coherent structures have so far been studied mainly in the elasto-inertial regime \cite{Lopez2019,Kumar2026}.
Here, we address this question via linear stability analysis and large-scale direct numerical simulations of viscoelastic flow through a cylindrical pipe at vanishing Reynolds number.
The simulations are enabled by the recent extension of the open-source Dedalus spectral framework to cylindrical coordinates, employing a tensorial formulation using a Jacobi polynomial radial basis that analytically enforces regularity at the pipe axis \cite{Burns2020,Vasil2016,Vasil2025}.
We first show that shear thinning induces a purely elastic center-mode linear instability at arbitrarily small Reynolds numbers, which is, however, easily suppressed by small amounts of polymer stress diffusivity.
The nonlinear states, in contrast, are remarkably robust: our simulations reveal axisymmetric narwhal states localized at the pipe centerline that travel downstream at a constant speed and, in sufficiently long pipes, form stable, spatially confined wave packets.
Surprisingly, and in stark contrast to their planar counterparts, these nominally 2D states remain stable against fully 3D perturbations for all parameters studied here.
Pipe-flow narwhals should therefore be directly observable in experiments, and may constitute the natural building blocks of purely elastic turbulence in cylindrical geometries.

\mysection{Governing equations and numerical details.}
We consider an incompressible, model dilute polymer solution flowing through a pipe with circular cross-section.
The computational domain is defined by $\left[0,1\right]\times\left[0,2\pi\right)\times\left[0,L_z\right)$ along the radial, $r$, azimuthal, $\phi$, and axial, $z$, directions of a cylindrical coordinate system, respectively, with periodic boundary conditions in $\phi$ and $z$.
The flow is driven by a constant pressure gradient applied in the $z$-direction.
The fluid is assumed to obey the dimensionless simplified Phan-Thien-Tanner (sPTT) constitutive model \citep{PhanThien1977},
\begin{align}
\label{eq:ptt}
 \partial_t \c
+ {\bm u}\cdot\nabla{\bm \c} & - \left(\nabla {\bm u}\right)^{\!\top}\cdot{\bm \c} - {\bm \c}\cdot\left(\nabla {\bm u}\right) \nonumber \\
&  = \kappa \nabla^{2} {\bm \c}
- \frac{{\bm \c}-\mathbb{I}}{\Wi}\big[ 1+ \epsilon\,\mathrm{Tr}\left( { \c} - \mathbb{I} \right) \big],  \\
\label{eq:ns}
\partial_t  {\bm u} + {\bm u}\cdot\nabla{\bm u} & +  \nabla p - \frac{\beta}{\Re} \nabla^2{\bm u}  =  \frac{1-\beta}{\Re\,\Wi}\nabla\cdot {\bm \c} + \frac{4}{\Re}\hat{\bf z}, \\
&\label{eq:incomp}
\nabla\cdot {\bm u} = 0,
\end{align}
where ${\bm \c}$ is the polymer conformation tensor, $\bm u$ is the fluid velocity, $p$ is the kinematic pressure, and $\hat{\bf z}$ is the streamwise unit vector; $\mathbb{I}$ denotes a unit tensor, while $\textrm{Tr}(\cdots)$ and $(\cdots)^{\!\top}$ are the trace and transpose, respectively.
The governing equations are made dimensionless using the pipe radius, $a$, the laminar Newtonian-equivalent centerline velocity, $U_{0}$, $a/U_{0}$, $(\eta_{s}+\eta_{p})U_{0}/a$, and $\eta_{p}U_{0}/a$ as units of length, velocity, time, pressure, and stress, respectively; here, $\eta_{s}$ and $\eta_{p}$ are the solvent and polymeric contributions to the total viscosity.
At the outer boundary, the fluid velocity obeys the no-slip condition, ${\bm u}(r=1)=0$, while the conformation tensor satisfies $\nabla^{2} {\bm \c}(r=1)=0$ \cite{Thomas2006}.

The flow is controlled by several dimensionless quantities.
The Weissenberg number, $\Wi=\lambda\,U_{0} / a$, describes the strength of fluid elasticity, while the Reynolds number, $\Re=\rho\,U_{0} a/(\eta_{s}+\eta_{p})$, gives the relevance of inertia.
The dimensionless stress diffusivity, $\kappa = D / (a\,U_{0})$, compares the rate of polymer diffusion to that of advection across the pipe radius, while $\beta = \eta_s/(\eta_s + \eta_p)$ is the viscosity ratio and $\epsilon$ controls the degree of shear thinning.
Here, $\rho$ is the density of the fluid, $\lambda$ is its Maxwell relaxation time, and $D$ is the polymer diffusion coefficient.
In this work, we choose the values of these parameters to approximate rheological behavior of the fluid used in the experiments of Pan \emph{et al.} \cite{Pan2013}; see \cite{Morozov2022} for details.
Thus, we set $\Re=10^{-2}$, $\beta=0.5$, $\epsilon=10^{-3}$, and vary $\Wi$ and $\kappa$, unless stated otherwise.
Equations \eqref{eq:ptt}-\eqref{eq:incomp} are solved numerically with the Dedalus spectral framework \cite{Burns2020}; see End Matter for details.

\mysection{Linear stability results.}
Linear stability analysis of viscoelastic pipe flow was previously reported for a rheologically simpler Oldroyd-B constitutive model corresponding to \eqref{eq:ptt}-\eqref{eq:incomp} with $\epsilon=\kappa=0$ \cite{Garg2018,Chaudhary2021}.
In the absence of shear thinning, the laminar velocity and stress profiles were found to become linearly unstable at sufficiently high values of $\Re$ and $\Wi$, with no instability reported for the purely elastic regime.
The presence of shear thinning significantly alters this behavior and induces a center-mode linear instability for arbitrarily small values of $\Re$ \cite{Skene2026preprint}.

\begin{figure*}[!ht]
\begin{centering}
\includegraphics[width=0.9\textwidth]{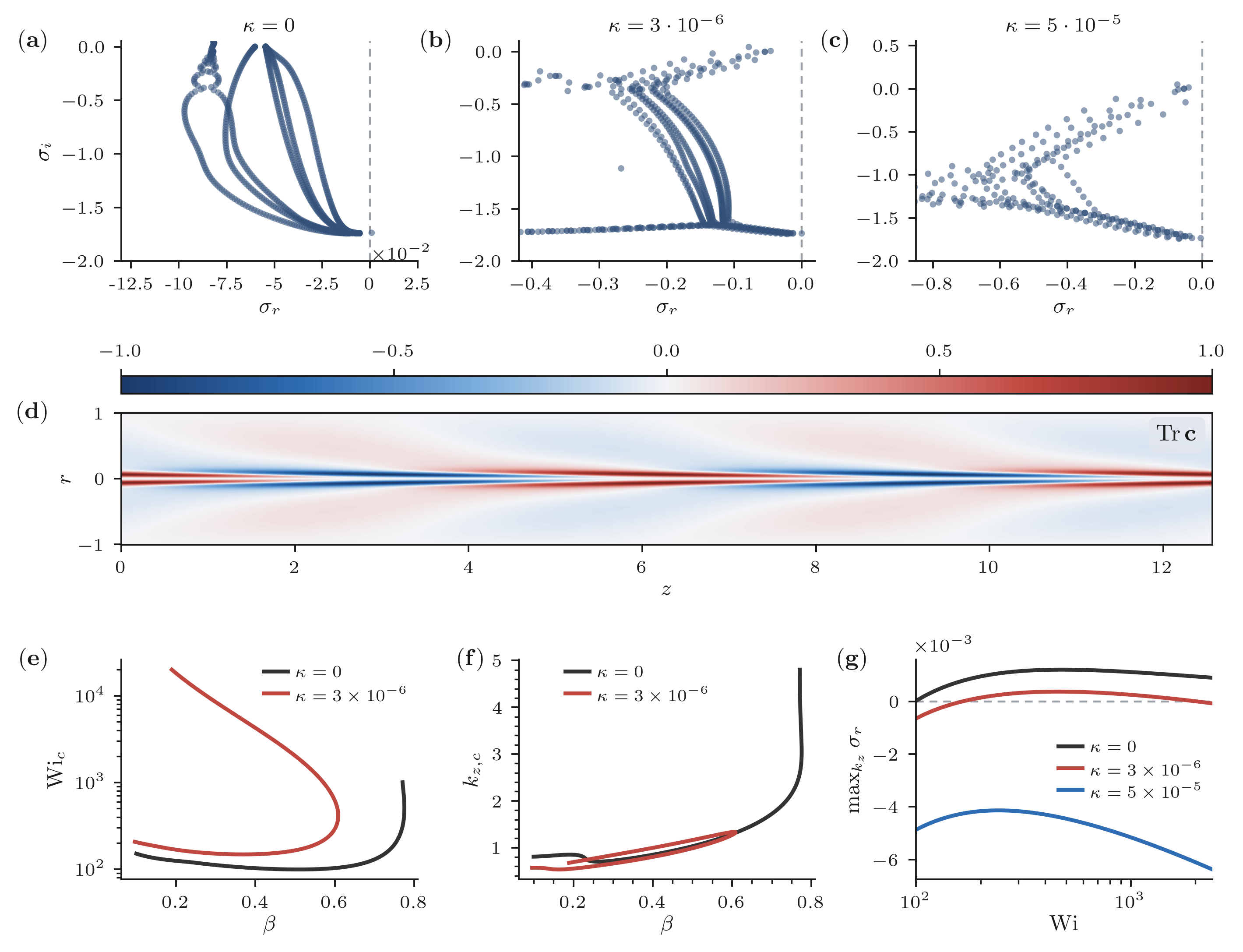} \\
\caption{Linear stability of the laminar state.
(a)--(c) Eigenvalue spectra for axisymmetric perturbations at $\mathrm{Wi}=180$, $\beta=0.5$, and $k_z=1$.
(d) Polymer stretch $\mathrm{Tr}\,\mathbf{c}$ of the unstable eigenmode from (a), normalized by its maximum.
(e) \& (f) Critical Weissenberg number, $\Wi_c$, and the corresponding wavenumber, $k_{z,c}$, as functions of $\beta$ for $\kappa=0$ (black) and $\kappa=3\cdot10^{-6}$ (red); for $\kappa=5\cdot10^{-5}$ the flow is linearly stable.
(g) Growth rate of the most unstable mode as a function of $\Wi$ at $\beta=0.5$ for $\kappa=0$ (black), $\kappa=3\cdot10^{-6}$ (red), and $\kappa=5\cdot10^{-5}$ (blue).
}
\label{linstabfig}
\end{centering}
\end{figure*}

The starting point of our analysis is the steady, unidirectional laminar profile, given in End Matter.
We assess its stability against infinitesimal modal perturbations $\propto e^{(\sigma_r+i \sigma_i) t + i m \phi + i k_z z}$, where $m$ and $k_z$ are azimuthal and streamwise wavenumbers, respectively, while $\sigma_r$ is the real-valued growth rate and $\sigma_i$ is the real-valued oscillation frequency.
Solving the associated generalized eigenvalue problem yields $\sigma_{r,i} = \sigma_{r,i}(k_z,m)$ for given values of the model parameters.
As in the Oldroyd-B case \cite{Chaudhary2021}, we observe that the most unstable mode is axisymmetric for all cases studied here, and we thus set $m=0$ below.

In Fig.~\ref{linstabfig}(a)-(c), we plot the eigenvalue spectra, $\sigma_i$ vs $\sigma_r$, for $\Wi=180$, $\beta = 0.5$, and $k_z=1$.
In the absence of polymer diffusivity, we observe a linearly unstable mode corresponding to $\sigma_r>0$.
The associated stress profile, shown in Fig.~\ref{linstabfig}(d) for $\kappa=0$, is localized around $r=0$, indicating that this is a center-mode, previously reported in channel and pipe flows \cite{Garg2018,Khalid2021a,Chaudhary2021,Khalid2021,Buza2022,Kerswell2024,Skene2026preprint}.
For higher values of stress diffusivity, the instability becomes weaker ($\kappa = 3 \! \cdot \! 10^{-6}$) until it disappears entirely ($\kappa = 5 \! \cdot \! 10^{-5}$).
We now demonstrate that this trend persists for a wide range of viscoelastic fluids.
We compute the linear neutral stability curves by finding the critical values of $\Wi_c$ and $k_{z,c}$ such that $\sigma_r(k_{z,c}, \Wi_c) = 0$ and $\partial \sigma_r(k_{z,c}, \Wi_c)/ \partial k_z = 0$.
In Figs.~\ref{linstabfig}(e)-(f), we plot $\Wi_c$ and $k_{z,c}$ as functions of $\beta$, which can be seen as a proxy for polymer concentration \cite{Larson1999,Morozov2015}.
Similar to the case studied above, we observe a purely elastic center-mode instability for a wide range of $\beta$ when $\kappa=0$.
For a small value of polymer diffusivity, $\kappa = 3 \! \cdot \! 10^{-6}$, the instability is pushed to a higher, bounded range of $\Wi$, while we observe no linear instability for $\kappa = 5 \! \cdot \! 10^{-5}$ for any values of $\Wi$ and $\beta$; we note that both values of $\kappa$ considered here are physical and representative of dilute polymer solutions used in previous microfluidic experiments as discussed in \cite{Morozov2022}.

Furthermore, we report that the growth rates associated with the purely elastic center-mode linear instability found here are small.
In Fig.~\ref{linstabfig}(g), we plot the growth rate of the most unstable mode, $\max_{k_z} \sigma_r$, as a function of $\Wi$ with $\beta = 0.5$.
After crossing the instability threshold, $\sigma_r=0$, the growth rate reaches a maximum and then slowly decreases with $\Wi$. For $\kappa = 3 \! \cdot \! 10^{-6}$, it eventually becomes negative again, and the flow restabilizes on the upper branch of the neutral curve, see Fig.~\ref{linstabfig}(e). For $\kappa = 5 \! \cdot \! 10^{-5}$, the growth rate remains negative for all $\Wi$. The implications of this observation for the nonlinear dynamics are discussed below.

\begin{figure*}[!ht]
\includegraphics[width=0.9\textwidth]{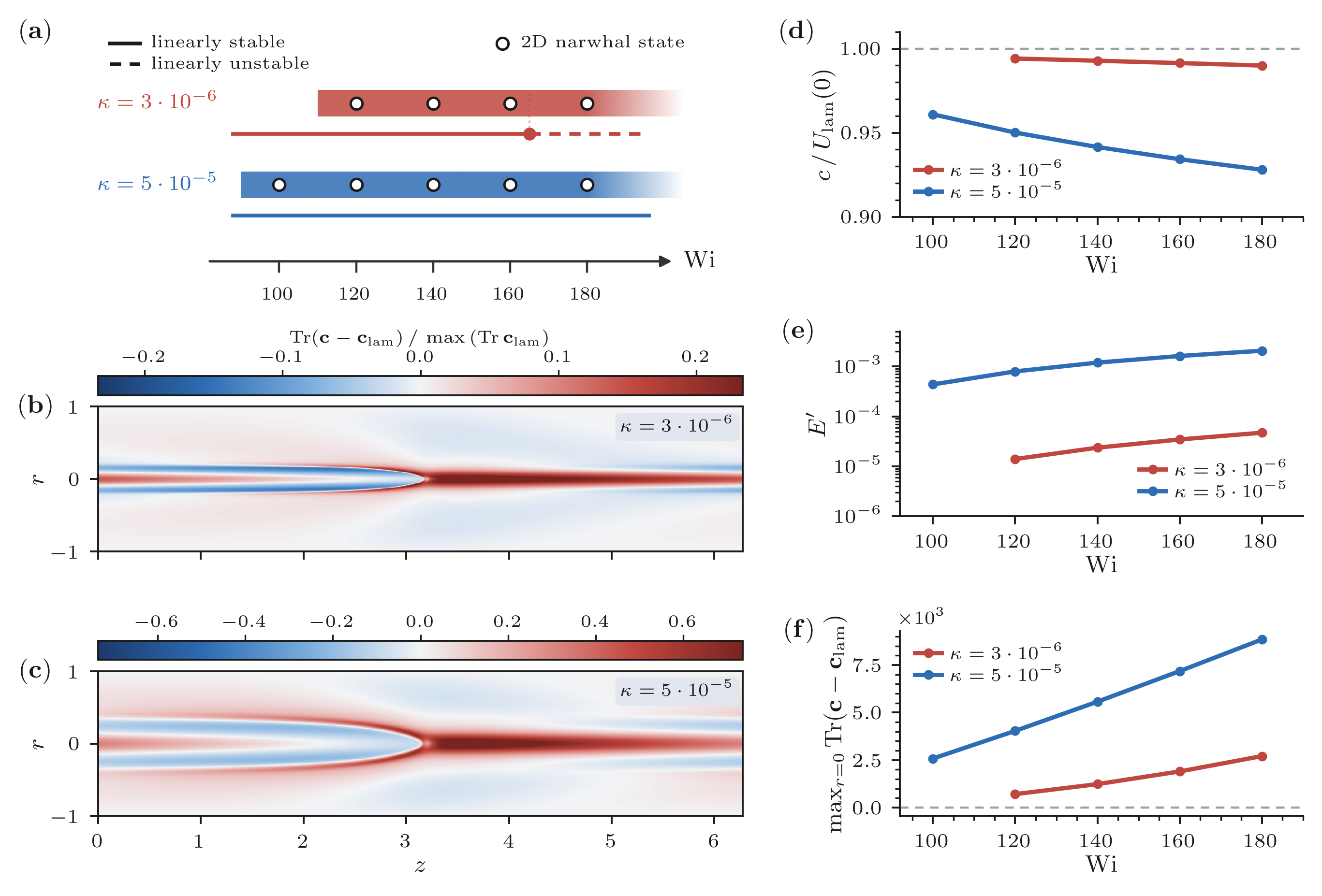}
\caption{Two-dimensional narwhal states in short pipes.
(a) Summary of the dynamics.
(b), (c) Spatial profiles of the polymer stretch at $\Wi=180$, relative to the laminar state.
(d), (e), and (f) The speed, the kinetic energy, and the maximum polymer stretch on the centerline, respectively.}
\label{shortpipesTW}
\end{figure*}

\mysection{Two-dimensional traveling wave solutions.}
While the linear instability discovered above is rather sensitive to small changes in polymer diffusivity, we now show that the nonlinear structures found here are robust and can be observed regardless of $\kappa$.
Motivated by the neutral stability curves in Figs.~\ref{linstabfig}(e)-(f), we perform direct numerical simulations of the axisymmetric version of Eqs.~\eqref{eq:ptt}-\eqref{eq:incomp} with $L_z = 2\pi$, corresponding to a domain size sufficient to support the most unstable linear mode.
For both values of the polymer stress diffusivity, $\kappa = 3 \! \cdot \! 10^{-6}$ and  $\kappa = 5 \! \cdot \! 10^{-5}$, we observe the emergence of nonlinear `narwhal' states with the characteristic profile of polymer stretch, $\mathrm{Tr}\,\bm{c}$, as shown in Fig.~\ref{shortpipesTW}(b)-(c).
These states are structurally similar to the two-dimensional states previously found numerically in purely elastic and elasto-inertial Kolmogorov flow \cite{Berti2008,Berti2010,Nichols2025,Lewy2025,Zhu_Kerswell_2026}, channel flows \cite{Page2020,Morozov2022,Dubief2022,Buza2022a,Beneitez2024}, and flow through a cylinder array \cite{Zhu2024preprint,King2026preprint}.
Similar to their channel-flow counterparts \cite{Morozov2025preprint,Goffin2026}, narwhals in a cylindrical pipe appear to be sustained by strong extensional flows generated by two stagnation points on the pipe centerline and the associated pair of counter-rotating vortices.
In steady state, narwhals travel downstream with a constant speed, Fig.~\ref{shortpipesTW}(d), exhibiting no chaotic dynamics.

The existence of such traveling-wave solutions is insensitive to the presence of an underlying linear instability.
For $\kappa = 3 \! \cdot \! 10^{-6}$, the base flow is linearly unstable above $\Wi\approx165$, and an infinitesimally small random flow perturbation is sufficient to drive the emergence of a nonlinear structure, similar to Fig.~\ref{shortpipesTW}(b)-(c); we note, however, that the typical time for this emergence is very large, owing to the small values of the growth rate, see Fig.~\ref{linstabfig}(g).
Once established, narwhals persist subcritically down to $\Wi\approx120$.
In the $\kappa = 5 \! \cdot \! 10^{-5}$ case, on the other hand, the base flow is linearly stable, and the narwhal solutions appear as a subcritical bifurcation.
We summarize this behavior in the bifurcation diagram, Fig.~\ref{shortpipesTW}(a), (d)-(f).

\mysection{Narwhals in long pipes.}
The simulations presented so far were performed in domains of length $L_z=2\pi$, chosen to accommodate a single wavelength of the most unstable linear mode.
To probe the intrinsic properties of the nonlinear narwhal states, in particular their natural streamwise extent \cite{Morozov2025preprint}, we now turn to much longer pipes, $L_z=30\pi$.
We fix $\Wi=180$ and consider the same two values of the stress diffusivity, $\kappa=3\!\cdot\!10^{-6}$ and $\kappa=5\!\cdot\!10^{-5}$, discussed above; the flow is again constrained to be axisymmetric.

\begin{figure*}[!ht]
\includegraphics[width=0.7\textwidth]{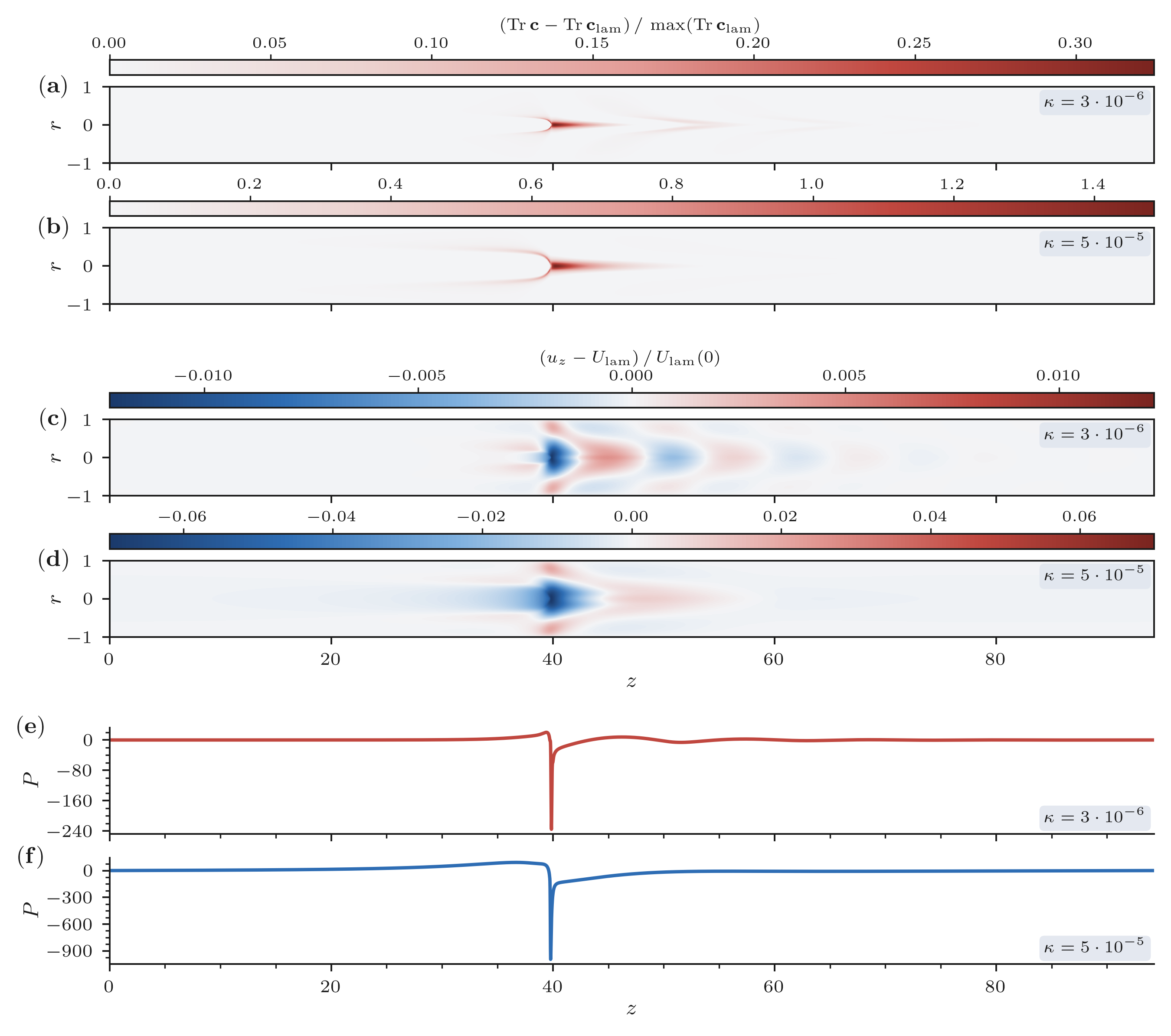}
\caption{Solitary two-dimensional narwhals in long pipes for $\Wi=180$.
(a), (b) Polymer stretch and (c), (d) streamwise velocity, relative to the laminar state.
(e), (f) Pressure on the centerline. The narwhals travel in the $+z$-direction.}
\label{longpipesTW}
\end{figure*}

In both cases, the flow settles into a solitary, spatially localized narwhal rather than a domain-filling pattern.
This is illustrated in Fig.~\ref{longpipesTW}, where we show the polymer stretch $\mathrm{Tr}\,\bm{c}$, the deviation of the local streamwise velocity from its laminar profile, and the pressure along the pipe centerline.
Away from the structure, all three fields relax back to their laminar values, confirming that the narwhal is a genuinely localized, solitary state.
Such localization is perhaps to be expected for $\kappa=5\!\cdot\!10^{-5}$, where the laminar state is linearly stable and the narwhal exists only subcritically.
It is far more surprising for $\kappa=3\!\cdot\!10^{-6}$, where the base flow is linearly unstable at $\Wi=180$: naively, one would expect the instability to grow throughout the domain and fill the entire pipe with narwhals.

To understand this localization, we consider the linear modes of the laminar flow that travel with the narwhal.
Here, we summarize the argument; see End Matter for supporting details.
Since the narwhal is steady in a frame moving with its speed $c$, its deviation from the laminar flow far from its core is small and steady in that frame, and must therefore be composed of such modes.
A tail that does not decay would require one of them to be neutral.
However, the only neutral modes of the laminar flow lie at the edges of its narrow unstable band and travel faster than the narwhal.
All modes traveling with the narwhal are thus damped, and the narwhal is necessarily isolated: ahead of it, the least-damped mode is oscillatory and produces the weak, decaying train visible in Fig.~\ref{longpipesTW}(c), while behind it the decay is monotonic.
Nor does the instability prevent the simulations from converging to this state from random initial conditions.
Since the unstable modes travel faster than the narwhal, growing perturbations cannot accumulate in its vicinity but drift ahead of it.
In an infinite pipe, they could nucleate a new narwhal only far ahead, after growing to
finite amplitude, so that narwhals would be separated by large gaps; in a periodic pipe, on the other hand, they re-enter behind the narwhal, catch up with it and are absorbed before they can grow appreciably.

\mysection{Stability to three-dimensional perturbations.}
All simulations discussed so far were constrained to be axisymmetric.
We now relax this restriction and assess whether the narwhal states survive in a fully three-dimensional pipe.
Following the methodology of \cite{Lellep2023}, we embed a converged two-dimensional narwhal into a three-dimensional domain and perturb it by adding a small amount of white noise (see End Matter for details).
We repeat this procedure across a range of Weissenberg numbers, for both values of the stress diffusivity $\kappa=3\!\cdot\!10^{-6}$ and $\kappa=5\!\cdot\!10^{-5}$, and in both short ($L_z=2\pi$) and long ($L_z=15\pi$) pipes.

\begin{figure}[!ht]
\includegraphics[width=1\columnwidth]{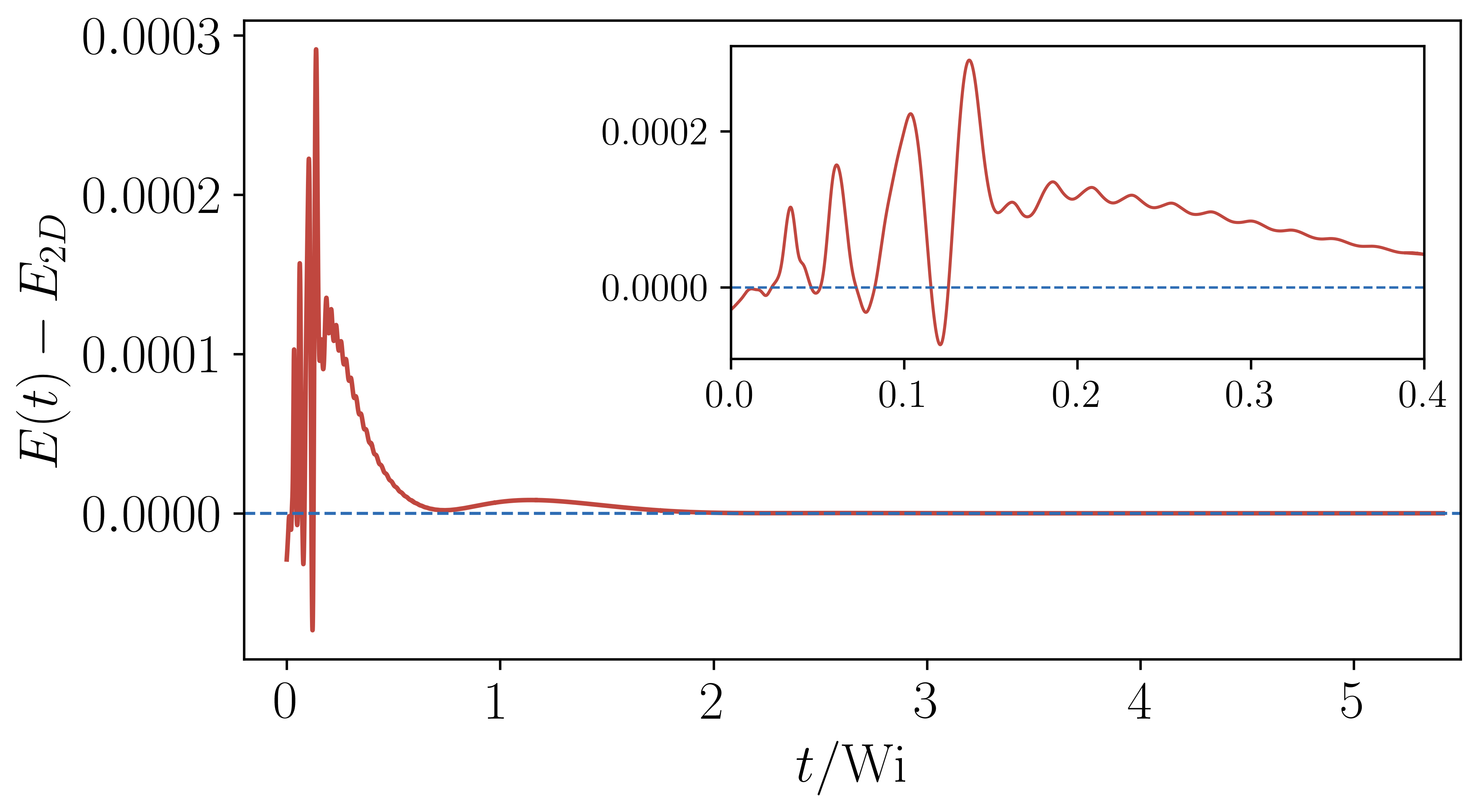}
\caption{Evolution of the kinetic energy of a perturbed narwhal in a three-dimensional pipe for $\Wi=180$, $L_z=2\pi$, and $\kappa=5 \cdot 10^{-5}$.
After a transient (highlighted in the inset), the flow returns to an axisymmetric, two-dimensional narwhal state.}
\label{fig4}
\end{figure}

In every case, the three-dimensional perturbations undergo a period of transient growth before decaying, and the flow returns to the axisymmetric narwhal state.
A representative example is shown in Fig.~\ref{fig4}, where we plot the kinetic energy of the flow as a function of time.
This behavior stands in sharp contrast to the planar case, where the analogous three-dimensional instability, a spanwise undulation of the two-dimensional narwhal whose wavelength is set by the half-channel width across a broad range of parameters \cite{Lellep2023}, drives the breakdown to disordered elastic turbulence \cite{Lellep2024}.
The cylindrical geometry seems to suppress this route: the compact azimuthal coordinate that replaces the spanwise direction may simply not afford enough room for the undulation to develop, consistent with a symmetry argument recently put forward in \cite{Rota2026preprint}.
While we cannot exclude its appearance under other conditions, this instability is suppressed for the broad range of parameters studied here.

\mysection{Conclusion.}
Our work demonstrates that shear thinning promotes a purely elastic center-mode linear instability in viscoelastic flow through a cylindrical pipe at vanishing Reynolds number, under conditions where it would otherwise be absent.
This instability is weak, in the sense that its growth rate remains small even far above threshold.
Importantly, its presence does not control the dynamics: even below threshold, finite-amplitude perturbations lead to the appearance of nonlinear narwhal traveling waves on timescales far shorter than those set by the linear growth rate.
We further demonstrate that in long domains these structures localize into solitary, spatially confined states.
Finally, they remain stable against three-dimensional perturbations in stark contrast to their planar counterparts.

These observations have direct implications for experiments \cite{Bonn2011,Samanta2013,Choueirie2021,Kamil2026preprint}.
In the purely elastic regime, the two-dimensional narwhals should be considerably easier to observe in pipes than in channels, where they are unstable states that the flow visits only fleetingly.
Their traveling-wave nature does not preclude chaotic dynamics: in a pipe, such fluctuations could arise from the wandering of narwhal positions within a long train, as was found in two-dimensional channel flow \cite{Morozov2025preprint}.
Establishing whether this mechanism indeed underlies purely elastic turbulence in pipes is a natural next step, and one that our results place within experimental reach.

\mysection{Acknowledgements.}
We thank Bj\"{o}rn Hof for insightful discussions.
This work was supported by a grant from the Simons Foundation International (SSRFA 6826, K.J.B., SFI-MPS-T-MPS-00007353, D.L.).
We acknowledge the EuroHPC Joint Undertaking for awarding this project access to the EuroHPC supercomputer LUMI, hosted by CSC (Finland) and the LUMI consortium through a EuroHPC Regular Access call (EHPC-EXT-2025E02-100).
This work also used the ARCHER2 UK National Supercomputing Service (https://www.archer2.ac.uk).
Support from the UK Turbulence Consortium (EPSRC grants EP/R029326/1 and EP/X035484/1), the UKRI Access to HPC call (APP95424), and the ARCHER2 team are gratefully acknowledged.
For the purpose of open access, the authors have applied a Creative Commons Attribution (CC BY) licence to any Author Accepted Manuscript version arising from this submission.

\bibliographystyle{apsrev4-2}
\bibliography{et_pipes}

\onecolumngrid
\section*{End Matter}
\twocolumngrid

\begin{table*}[!ht]
\caption{Simulation parameters}
\label{tab:numerics}
\begin{ruledtabular}
\begin{tabular}{ccccccccc}
Dimension & $N_z$ & $N_r$ & $N_\phi$ & $L_z$ & $\mathrm{Wi}$ & $\Delta t$ & CPU cores used & Simulation Time, h \\
\hline
2D (short) & $1024$ & $256$ & -- & $2\pi$ & $60$, $80$, $100$, $\cdots$, $180$ & $0.001$ & $256$ & $144$--$264$ \\
2D (long) & $7680$ & $384$ & -- & $30\pi$  & 180 & $0.003$ & $2304$ & $552$ \\
3D (short) & $1024$ & $256$ & $64$ & $2\pi$ & $180$, $250$ & $0.001$ & $16384$ & $672$\\
3D (long) & $3840$ & $384$ & $64$ & $15\pi$  & 180, 250 & $0.002$ & $32768$ & $168$ \\
\end{tabular}
\end{ruledtabular}
\end{table*}

\mysection{Direct numerical simulations.}
Equations \eqref{eq:ptt}-\eqref{eq:incomp} are solved numerically with an MPI-parallelized and fully dealiased pseudo-spectral code developed within the Dedalus framework \cite{Burns2020}.
The velocity, conformation tensor, and pressure follow a spin-weighted scalar-vector-tensor polar decomposition based on generalized Zernike polynomials \cite{Vasil2016}.
We represent the streamwise and angular directions with Fourier series, with the total spectral resolution being given by the number of modes in each direction, $(N_z,N_r,N_\phi)$.
Two-dimensional simulations refer to all fields being independent of the azimuthal coordinate, $\phi$, with $u_\phi = c_{r\phi} = c_{\phi z} = 0$.
Temporal integration employs a four-stage, third-order implicit-explicit Runge-Kutta method \cite{Ascher1997}.
Data are sampled at intervals of $10$ time units for full-state snapshots and $0.1$ time units for the kinetic energy.
A summary of all production runs reported here is given in Table \ref{tab:numerics}.
As mentioned in the main text, we set $\Re=10^{-2}$, $\beta=0.5$, $\epsilon=10^{-3}$, and vary $\Wi$.
Each run was performed twice, with $\kappa=5\!\cdot\!10^{-5}$ and $\kappa=3\!\cdot\!10^{-6}$, to assess the influence of the center-mode instability on the ensuing non-linear dynamics.

All two-dimensional simulations were started from an initial condition comprising the laminar state and axisymmetric Gaussian white noise of zero mean added to the $c_{zz}$-component of the conformation tensor.
The amplitude of the noise was set to be $5\%$ of the maximum value of $c_{zz}$ in the laminar state.
The simulations were continued until the time-derivative of the kinetic energy, $|dE/dt|$, dropped below $10^{-12}$.

The initial conditions for the three-dimensional simulations were constructed by embedding the steady, traveling-wave solutions from the corresponding two-dimensional runs within a three-dimensional domain.
To break rotational symmetry, we added a Gaussian white noise of zero mean to $c_{r\phi}$ and $c_{\phi z}$, where the amplitude of the noise was varied between $1-20\%$ of the maximum value of $c_{zz}$ in the two-dimensional narwhal state.
All three-dimensional simulations thus initialized eventually returned to the original two-dimensional state.
The short-domain runs, see Table \ref{tab:numerics} for details, were stopped when $|dE/dt|$ dropped below $10^{-12}$, while the long-domain runs were stopped significantly earlier, when $|dE/dt|$ dropped below $10^{-6}$, in view of the excessive computational cost of those runs.

\mysection{Laminar profile.}
The equations of motion, \eqref{eq:ptt}-\eqref{eq:incomp}, admit a steady, unidirectional laminar solution.
For $\kappa = 0$, we find the exact analytical solution of the following form
\begin{align}
    \boldsymbol{u} &= U_\mathrm{lam}\, \hat{\bf z}, \\
    \c &= \mathbb{I} + \frac{(\hat{\bf r} + 2 \tau_{rz}\, \hat{\bf z} ) \otimes (\hat{\bf r} + 2 \tau_{rz}\, \hat{\bf z}) - \hat{\bf r} \otimes \hat{\bf r} }{2},
\end{align}
where
\begin{align}
    U_\mathrm{lam}(r) &= \frac{1-r^{2}}{\beta} + \frac{1-\beta}{\beta} \frac{w(\zeta r) - w(\zeta)}{
    \zeta^{2}}, \\
    \tau_{rz}(r) &= - \Wi \, \frac{w'(\zeta r)}{\zeta},
\end{align}
with the parameter $\zeta = \Wi \sqrt{54 \beta\,\epsilon}$, and elastic flow adjustment profile,
\begin{align}
    w(y) &= \frac{9}{2} \left(\cosh\! \left[\frac{2}{3} \text{arcsinh}(y)\right] - \frac{1}{2}\right)^{\!2}
\end{align}
This solution is equivalent to previous results \cite{Oliveira1999,Cruz2005} which used cube roots.
The trigonometric representations here are computationally reliable and simple to implement.
For small $\kappa > 0$, the solutions are close to the above profile with slight adjustments near $r=0$ and $r=1$.
Newton's method for the laminar profile converges within a single iteration when initiated with the $\kappa=0$ solution.

\mysection{Narwhal localization.}
Here, we detail the argument of the main text for the localization of the two-dimensional narwhal for $\kappa=3\cdot10^{-6}$.
Far from its core, the narwhal is a small, steady perturbation of the laminar state in the frame $z'=z-ct$, with $c\approx0.99\,U_\mathrm{lam}(0)$, see Fig.~\ref{shortpipesTW}(d).
We write the equations linearized about the laminar state, for axisymmetric perturbations without swirl, $\hat{\mathbf{q}}(r)\,e^{\sigma t+ik_zz}$ with $u_\phi=c_{r\phi}=c_{\phi z}=0$, as $\mathsf{L}(k_z)\hat{\mathbf{q}}=\sigma\mathsf{M}\hat{\mathbf{q}}$, where $\mathsf{L}$ and $\mathsf{M}$ are the operators of the linear stability analysis of the main text.
The tails are then superpositions of the solutions of
\begin{align}
\big[\mathsf{L}(k_z)+ik_zc\,\mathsf{M}\big]\hat{\mathbf{q}}=0
\label{eq:spatlinstab}
\end{align}
with complex $k_z$.
Modes with $\mathrm{Im}\,k_z>0$ ($\mathrm{Im}\,k_z<0$) decay ahead of (behind) the narwhal, while the nonlinear core connects the two tails and sets their amplitudes.
Equation~\eqref{eq:spatlinstab} is solved numerically by Chebyshev collocation in $r$ at two resolutions, $100$ and $150$ grid points, to assess convergence.
Apart from the trivial $k_z=0$, corresponding to constant pressure, no eigenvalue lies on the real axis.
The temporal stability analysis of the main text shows that the laminar flow is unstable only for $0.899<k_z<1.095$, with maximal growth rate $\sigma_r\approx 7\cdot10^{-5}$ at $k_z=0.991$.
The neutral modes at the edges of this band, its only neutral modes, travel at $0.9963\,U_\mathrm{lam}(0)$ and $0.9975\,U_\mathrm{lam}(0)$, faster than the narwhal.
At the longer wavelengths, where the eigenmode corresponding to this branch travels with speed $c$, it is damped.
Ahead of the narwhal, the least-damped solution of Eq.~\eqref{eq:spatlinstab} is the oscillatory pair $k_+=\pm0.575+0.101i$.
Fitting the simulated deviations of $\mathrm{Tr}\,\mathbf{c}$ and $u_z$ from their laminar values by a sum of exponentials $e^{ik_zz}$ ahead of the narwhal gives $k_z=\pm0.556+0.110i$ at all radii tested, within $10\%$ of $k_+$.
Behind the narwhal, all solutions are non-oscillatory, the least damped solution of Eq.~\eqref{eq:spatlinstab} being $k_-=-0.032i$.
This mode would dominate only far behind the narwhal, a region not reached in the present pipe, as the structures ahead of the narwhal re-enter through the periodic boundary.

The linear instability does not destroy the narwhal because, in its frame, the instability is convective.
Indeed, in a frame moving with speed $V$, the impulse response of the laminar flow along the ray $z=Vt$ grows as $e^{\sigma_\mathrm{abs}(V)\,t}$, where $\sigma_\mathrm{abs}(V)=[\sigma(k_*)+ik_*V]_r$ and $k_*$ is the saddle point $d\sigma/dk_z|_{k_*}=-iV$ satisfying the Briggs-Bers pinching condition \cite{Huerre1990}.
We continue the saddle in $V$ from the group velocity of the most unstable mode, $c_g=1.0030\,U_\mathrm{lam}(0)$, where it lies on the real axis.
We find $\sigma_\mathrm{abs}>0$ only for $1.0020<V/U_\mathrm{lam}(0)<1.0043$ and decreases monotonically below this range, down to the lowest speed computed, $V\approx U_\mathrm{lam}(0)$; the narwhal speed lies below this range.
Growing perturbations thus drift ahead of the narwhal and, in the periodic pipe, return to it after circling around.
For the parameters studied here, the time for a growing perturbation to return to the narwhal is $\approx20$--$25\,\mathrm{Wi}$, while the small growth rate ensures that it grows by at most $\approx40\%$ during that time.

\end{document}